\documentclass[%
 reprint,
 amsmath,amssymb,
 aps,
prb,
]{revtex4-2}

\usepackage{graphicx}% Include figure files
\usepackage{dcolumn}% Align table columns on decimal point
\usepackage{bm}% bold math
\graphicspath{ {./images/} }
\usepackage{wrapfig}
\usepackage{enumitem}
\usepackage{amsmath,stackengine}
\stackMath
\usepackage{amssymb}
\usepackage{array}
\usepackage{marginnote}
\usepackage{comment}
\usepackage{url}
\usepackage{esint}
\usepackage{multirow}
\usepackage[caption=false]{subfig}
\usepackage{tikz}
\usetikzlibrary{arrows.meta}

\usepackage{mathtools}
\usepackage{listings}
\usepackage[dvipsnames]{xcolor}
\usepackage[colorlinks, allcolors=NavyBlue]{hyperref}
\usepackage{units}
\usepackage{pgfplots}
\pgfplotsset{compat=1.9, , every axis/.append style={font=\scriptsize}}
\usepackage{xspace}
\usepackage{mathrsfs}
\usepackage{physics}

\newcommand{\mb}{\mathbf}

\renewcommand{\H}{\mathcal{H}}
\newcommand{\E}{\mathcal{E}}
\newcommand{\Ht}{\widetilde{\mathcal{H}}}
\newcommand{\Et}{\widetilde{\mathcal{E}}}

\renewcommand{\Re}{\real\mathrm{e}\,}
\renewcommand{\Im}{\imaginary\mathrm{m}\,}

\begin{document}

\title{Which DVCS Observables Constrain Compton Form Factors?}

\author{Meilin Ranjan}
\author{Brandon B. Le}
\author{D. Keller}
\affiliation{
Department of Physics, University of Virginia, Charlottesville, Virginia 22904, USA
}

\date{\today}

\begin{abstract}
    Compton form factors (CFFs) play a central role in deeply virtual Compton scattering (DVCS), where they encode the nonperturbative hadronic structure described by generalized parton distributions (GPDs). Recovering CFFs from measured observables within the Belitsky--Kirchner--M\"uller (BKM) formalism is a nonlinear inverse problem that can be severely ill-constrained depending on the available data and the kinematic regime. In this paper, we investigate whether singular-value decomposition (SVD) of the BKM Jacobian can provide a practical diagnostic for assessing the local stability of numerical CFF extractions. We compare several singular value metrics against pseudodata extractions and propose a constraint-strength metric as a crude demonstration of the potential utility of this Jacobian analysis. We find that the constraint strength assists in identifying which observable sets constrain the eight real CFF components at fixed kinematics and predicts kinematic regimes where extraction may be inherently difficult. We then test the diagnostic against experimental extractions using JLab Hall A cross-section and beam-spin-asymmetry measurements and find general anticorrelations between constraint strength and extraction variance for most CFFs. Finally, we discuss how the diagnostic can be systematically improved by incorporating existing constraints and prior information on CFF magnitudes.
\end{abstract}

\maketitle

\tableofcontents

\begin{comment}
\color{red}
    Todo:
\begin{enumerate}
    \item Best plots for paper figures
    \item Statistics to summarize everything
    \item Experimental data
\end{enumerate}

Outline
\begin{enumerate}
    \item Introduction
    \item Theory
    \item Methodology
    \begin{itemize}
        \item SVD and Jacobian stuff
        \item All da metrics
        \item Pseudodata generation
        \item Extraction process
    \end{itemize}
    \item Results
    \begin{itemize}
        \item Everything sucks except for that one thing
        \item \emph{Nice example plots + statistics to summarize everything else to show that everything else is kinda nice (but not as nice as the plots)}
    \end{itemize}
    \item Experimental Test
    \begin{itemize}
        \item \emph{NEW: First discuss the current state of experimental DVCS data}
        \item \emph{Predict how good experimental data should constrain CFFs and do the extraction}
        \item Maybe say what they're measuring sucks
    \end{itemize}
    \item Conclusions
\end{enumerate}
\color{black}
\end{comment}

\section{Introduction}

Deeply virtual Compton scattering (DVCS) provides a unique probe for understanding how quarks and gluons are distributed in the proton. In this process, a proton absorbs a highly virtual photon and emits a real photon, recoiling intact, and the momentum transferred to the recoiling proton gives access to generalized parton distributions (GPDs), which at zero skewness describe how the transverse distribution of partons varies with the fraction of the proton's longitudinal momentum they carry~\cite{Ji2_97, JiOs1997, Burkardt:2000za, diehl2003generalized, belitsky2005unraveling}. Moments of these distributions also connect DVCS to the contributions to the quark and gluon contributions to the proton's angular momentum via Ji's sum rule~\cite{Ji1_97}. The quantities that enter the scattering amplitude are Compton form factors (CFFs), obtained by integrating the GPDs over the parton momentum fraction, weighted by calculable hard-scattering coefficients~\cite{Belitsky2002, Ji2_97, Collins:1998be}. For the four leading-twist quark CFFs, $\H$, $\E$, $\Ht$, and $\Et$, extracting the real and imaginary parts at a single kinematic point requires determining eight quantities from measured cross sections and asymmetries.

Extracting CFFs from data is difficult because the measured quantities depend nonlinearly on several CFFs. The interference between the DVCS and Bethe--Heitler amplitudes is linear in combinations of CFFs, while the squared DVCS amplitude contains products of CFFs~\cite{Belitsky2002, Belitsky2010}. Changes in one component can therefore compensate for changes in another, allowing different sets of CFF values to reproduce the same measurements within experimental uncertainties~\cite{Adams:2024pxw, Almaeen:2024guo, Hossen:2024qyw}. This degeneracy is especially important in local extractions, where the CFFs are fitted independently at each kinematic point, without imposing a common functional form across bins~\cite{Guidal:fit08, Moutarde:fit09, Guidal:Htilde10, Kumericki:fitHermes14, BoerGuidal:fit14, Dupre}. The ability to separate two correlated CFFs then depends on whether the observables measured in the same bin probe different combinations of them~\cite{Belitsky:2001uw, Shiells:2021xqo, Guo:2022cgq}. For example, local fits to unpolarized and beam-helicity-dependent cross sections at Jefferson Lab (JLab) primarily constrained $\Im\H$~\cite{Guidal:fit08, Dupre, BoerGuidal:fit14, Kriesten:2019jep}. Longitudinal target-spin asymmetries provided a constraint on $\Im\Ht$~\cite{Guidal:fitCLAS10, seder2015longitudinal, pisano2015single}, and in CLAS bins where target-spin and double-spin asymmetries were available, including them in the fit reduced the uncertainty on $\Im\H$~\cite{Dupre, Dupre:2016mai}.

The CFF uncertainties obtained in a fit depend on both the observables included and on the assumptions used to relate different kinematic points. Global neural network fits have explored this dependence by varying the parameterization of the CFFs and by imposing dispersion relations between their real and imaginary parts~\cite{Moutarde:2019tqa, Kumericki:2011rz, Cuic:2020iwt, Mezrag:2026wcf}. At the level of individual kinematic bins, likelihood analyses and variational autoencoders have characterized the range of CFF values compatible with unpolarized cross sections~\cite{Adams:2024pxw, Almaeen:2024guo, Hossen:2024qyw}, while local fits to JLab data have been used to develop and test classical and quantum neural network extractions~\cite{CaleroDiaz:2025luc, Le:2025swl, Le:2026xub}. Studies of proposed measurements have added beam-charge or spin-asymmetry pseudodata to existing fits and evaluated the resulting change in CFF uncertainties~\cite{CLAS:2021gwi, Dutrieux:2021ehx, Cao:2023wyz, Huang:2025wdq}.

In this work, we take a natural next step to examine whether we can anticipate which additional measurement will best constrain a given CFF, given the observables already available in a kinematic bin. We derive a constraint strength metric from the uncertainty-weighted Jacobian to quantify how strongly each set of observables respons to small changes in the CFFs relative to the measurement uncertainties. By comparing this metric with the results simultaneous fits of all eight real CFF components, we test whether it can accurately predict where an extraction is weakly constrained and suggest which measurements are likely to improve it.

The remainder of this paper is organized as follows. Section~\ref{sec:theory} reviews the CFF dependence of the cross section and asymmetries in the Belitsky--Kirchner--M\"uller formalism. Section~\ref{sec:methodology} introduces the Jacobian diagnostics and the local extraction procedure. Section~\ref{sec:results} compares the diagnostics with pseudodata extractions, and Sec.~\ref{sec:improvements} examines their dependence on the reference CFFs, measurement uncertanties, azimuthal sampling, and CFF scales. Section~\ref{sec:experimental} applies the analysis to JLab Hall A data, and Sec.~\ref{sec:conclusions} concludes.

\section{Theoretical framework}
\label{sec:theory}

Deeply virtual Compton scattering (DVCS) is the exclusive leptoproduction process
\begin{equation}
    e(k) + p(P)\to e(k') + p(P') + \gamma(q'),
\end{equation}
with exchanged virtual-photon momentum $q = k-k'$ and virtuality $Q^2 = -q^2$. We use the standard DVCS variables $x_B = Q^2/(2P\cdot q)$, $t = (P' - P)^2$, $y = (P\cdot q)/(P\cdot k)$, and we use $\phi$ to denote the azimuthal angle between the leptonic and hadronic planes. At leading twist, the skewness is $\xi \simeq x_B/(2-x_B)$ up to target-mass and finite-$t$ corrections~\cite{Belitsky2002, diehl2003generalized}.

The measured photon electroproduction amplitude is the coherent sum of the Bethe--Heitler and DVCS amplitudes $\mathcal{T} = \mathcal{T}_{\rm BH} + \mathcal{T}_{\rm DVCS}$, so 
\begin{equation}
    |\mathcal{T}|^2 = |\mathcal{T}_{\rm BH}|^2 + |\mathcal{T}_{\rm DVCS}|^2 + \mathcal{I},
\end{equation}
where
\begin{equation}
    \mathcal{I} = \mathcal{T}_{\rm BH}\mathcal{T}_{\rm DVCS}^* + \mathcal{T}_{\rm BH}^*\mathcal{T}_{\rm DVCS}
\end{equation}
is the BH-DVCS interference term. The BH amplitude is fixed by QED and by the proton form factors $F_1(t)$ and $F_2(t)$, while the DVCS amplitude contains the nonperturbative Compton form factors (CFFs)~\cite{belitsky2005unraveling}. At leading twist for a proton target, the four complex quark CFFs are $\mathcal{F} = \{\H,\E,\Ht,\Et\}$, which we collect into the eight real components
\begin{equation}
    \mb{p} = \qty(\Re\H,\Re\E,\Re\Ht,\Re\Et,\Im\H,\Im\E,\Im\Ht,\Im\Et).
\end{equation}
The goal of this work is to determine which directions in this eight-dimensional CFF space are locally visible to different subsets of DVCS observables.

\subsection{CFFs and BKM}

The four twist-two CFFs enter different polarization structures of the DVCS amplitude. The CFF $\mathcal{H}$ is generated by the unpolarized, nucleon-helicity-conserving GPD $H$. In proton DVCS at JLab valence-region kinematics, $\mathcal{H}$ often provides the dominant contribution to unpolarized and beam-spin observables because it enters the leading unpolarized interference combination multiplied by the Dirac form factor $F_1$~\cite{Guidal:fit08,Moutarde:fit09}.

The CFF $\mathcal{E}$ is generated by the nucleon-helicity-flip GPD $E$. In the leading-twist unpolarized interference combination, $\mathcal{E}$ is multiplied by $-t/(4M^2)$ and the Pauli form factor $F_2$. Its contribution is therefore kinematically suppressed near the forward limit, although it need not be negligible at moderate $-t$. The second moments of the GPDs $H$ and $E$ are related to the total partonic angular momentum through Ji's sum rule~\cite{Ji1_97}. Improving experimental sensitivity to $\mathcal{E}$, and thereby constraining the underlying GPD $E$, is consequently an important motivation for measurements involving target and recoil polarization and complementary charge-sensitive observables~\cite{diehl2003generalized,belitsky2005unraveling}.

The CFF $\widetilde{\mathcal{H}}$ is generated by the axial, nucleon-helicity-conserving GPD $\widetilde H$. In the unpolarized interference combination, it enters with a factor $\xi \simeq x_B/(2-x_B)$ multiplying $F_1+F_2$, whereas the longitudinally polarized-target combination contains an unsuppressed contribution proportional to $F_1\widetilde{\mathcal{H}}$. Longitudinal target-spin information is therefore especially useful for separating the CFF directions dominated by $\mathcal{H}$ and $\widetilde{\mathcal{H}}$~\cite{seder2015longitudinal,pisano2015single}.

Finally, the CFF $\widetilde{\mathcal{E}}$ is generated by the axial, nucleon-helicity-flip GPD $\widetilde E$, whose first moment is related to the nucleon pseudoscalar form factor. At leading twist, $\widetilde{\mathcal{E}}$ does not enter the unpolarized interference combination, but it does contribute to the longitudinally polarized-target combination. It is therefore generally only weakly constrained by unpolarized cross sections and beam-spin asymmetries alone, making polarized-target observables and additional polarization-sensitive or power-suppressed contributions important for improving its visibility~\cite{Belitsky2002}.

Following the BKM formalism~\cite{Belitsky2002, Belitsky2010}, which expresses the photon electroproduction cross section as a harmonic expansion in the azimuthal angle $\phi$ between the lepton and hadron scattering planes, we have
\begin{widetext}
\begin{align}
    |\mathcal{T}_{\mathrm{BH}}|^2 &=
    \frac{e^6}{x_B^2y^2(1+\varepsilon^2)^2t\mathcal P_1(\phi)\mathcal P_2(\phi)}\left[c_0^{\mathrm{BH}}  + \sum_{n=1}^{2} c_n^{\mathrm{BH}}\cos(n\phi) + s_1^{\mathrm{BH}}\sin\phi\right], \label{eq:BH_harmonic} \\
    |\mathcal{T}_{\mathrm{DVCS}}|^2 &= \frac{e^6}{y^2Q^2}\left[c_0^{\mathrm{DVCS}} + \sum_{n=1}^{2}\left(c_n^{\mathrm{DVCS}}\cos(n\phi) + s_n^{\mathrm{DVCS}}\sin(n\phi)\right)\right], \label{eq:DVCS_harmonic} \\
    \mathcal{I} &= \frac{e_\ell e^6}{x_By^3t\,\mathcal P_1(\phi)\mathcal P_2(\phi)}\left[c_0^{\mathcal I} + \sum_{n=1}^{3}\left(c_n^{\mathcal I}\cos(n\phi) + s_n^{\mathcal I}\sin(n\phi)\right)\right]. \label{eq:I_harmonic}.
\end{align}
\end{widetext}
Here, $e_\ell = \pm 1$ is the lepton-charge sign, $\lambda = \pm1$ is the lepton helicity, $\Lambda = \pm1$ is the longitudinal target polarization, and $\mathcal{P}_1(\phi)$ and $\mathcal{P}_2(\phi)$ are the BH lepton propagators. The BH coefficients are fixed by elastic form factors, the interference
coefficients are linear in CFFs, and the DVCS-squared coefficients are
bilinear in CFFs. The twist-two unpolarized interference combination is
\begin{equation}
    \mathcal{C}^{\mathcal{I}}_{\rm unp} = F_1\H + \frac{x_B}{2-x_B}(F_1 + F_2)\Ht - \frac{t}{4M^2}F_2\E,
\end{equation}
and for a longitudinally polarized target, the corresponding twist-two combination is
\begin{equation}
\begin{split}
    \mathcal{C}^{\mathcal{I}}_{\rm LP} &= \frac{x_B}{2-x_B}(F_1 + F_2)\qty(\H + \frac{x_B}{2}\E) + F_1\Ht \\
    &\quad -\frac{x_B}{2-x_B}\qty(\frac{x_B}{2}F_1 + \frac{t}{4M^2}F_2)\Et.
\end{split}
\end{equation}
The dominant twist-two interference coefficients are
\begin{align}
    c_{\rm 1,unp}^{\mathcal{I}} &= -8K(2-2y+y^2)\,\Re\mathcal{C}^{\mathcal{I}}_{\rm unp},\label{eq:c1unpI} \\
    s_{\rm 1,unp}^{\mathcal{I}} &= 8K\lambda y(2-y)\,\Im \mathcal{C}^{\mathcal{I}}_{\rm unp}
\end{align}
for an unpolarized target, and
\begin{align}
    c_{\rm 1,LP}^{\mathcal{I}} &= -8\Lambda K\lambda y(2-y)\,\Re\mathcal{C}^{\mathcal{I}}_{\rm LP}, \\
    s_{\rm 1,LP}^{\mathcal{I}} &= 8\Lambda K(2-2y+y^2)\,\Im \mathcal{C}^{\mathcal{I}}_{\rm LP} \label{eq:s1LPI}
\end{align}
for a longitudinally polarized target. The BKM kinematic factor $K$ vanishes at the boundary of the physical phase space. Equations~\eqref{eq:c1unpI}--\eqref{eq:s1LPI} show explicitly how beam charge, beam helicity, and target polarization select different real and imaginary parts of the CFF combinations~\cite{Belitsky2002, guo2022generalized}. The squared DVCS term is bilinear in CFFs, and its leading unpolarized coefficient is
\begin{equation}
    c_{\rm 0,unp}^{\rm DVCS} = 2(2-2y+y^2)\mathcal{C}_{\rm unp}^{\rm DVCS},
\end{equation}
where $\mathcal{C}_{\rm unp}^{\rm DVCS}$ contains products such as $|\H|^2$, $|\Ht|^2$, $\H\E^* + \E\H^*$, and $\Ht\Et^* + \Et\Ht^*$ with BKM kinematic weights.

\subsection{DVCS observables}

The unpolarized cross section is the beam- and target-spin averaged rate, which we denote by $\mathrm{XS}(\phi)\equiv\sigma_{UU}^{e_\ell}(\phi)$. For a fixed lepton charge,
\begin{equation}
    \mathrm{XS}(\phi)\equiv\sigma_{UU}^{e_\ell}(\phi) = \sigma_{UU}^{\rm BH}(\phi) + \sigma_{UU}^{\rm DVCS}(\phi)  + \sigma_{UU}^{\mathcal{I}}(\phi),
\end{equation}
where at twist two, the leading CFF-dependent interference part is
\begin{equation}
    \sigma_{UU}^{\mathcal{I}}(\phi) = \mathcal{N}_{\mathcal{I}}\frac{c_{\rm 0,unp}^{\mathcal{I}} + c_{\rm 1,unp}^{\mathcal{I}}\cos\phi + \cdots}{\mathcal{P}_1(\phi)\mathcal{P}_2(\phi)}
\end{equation}
and the leading DVCS part is
\begin{equation}
    \sigma_{UU}^{\rm DVCS}(\phi) = \mathcal{N}_{\rm DVCS}\qty[c_{\rm 0,unp}^{\rm DVCS} + \cdots].
\end{equation}
Here, $\mathcal{N}_{\mathcal{I}}$ and $\mathcal{N}_{\rm DVCS}$ absorb the common phase-space and
kinematic normalizations. The interference part gives linear sensitivity to $\Re\H$, $\Re\E$, and $\Re\Ht$ through $\Re\mathcal{C}_{\rm unp}^{\mathcal{I}}$, while the DVCS term gives bilinear sensitivity to all four complex CFFs. XS is therefore information-rich but entangled in the sense that it combines a known BH contribution, linear real interference information, and nonlinear DVCS information~\cite{defurne2017glimpse, georges2022deeply, kriesten2022theory}. Unpolarized cross sections are essential in global and local fits, but they don't by themselves provide a clean measurement of all eight CFF components~\cite{Guidal:fit08, Moutarde:fit09, Moutarde:2019tqa, Adams:2024pxw}. In the present SVD analysis, XS contributes absolute cross-section information and real interference sensitivity, though its usefulness remains kinematics-dependent because of BH dominance and bilinear CFF correlations.

For an unpolarized target, the cross section for beam helicity $\lambda = \pm 1$ can be decomposed as $\sigma_{\lambda,U}^{e_\ell}(\phi) = \sigma_{UU}^{e_\ell}(\phi) + \lambda\sigma_{LU}^{e_\ell}(\phi)$. The beam-spin asymmetry is then
\begin{equation}
    \mathrm{BSA}(\phi) \equiv A_{LU}(\phi) = \frac{\sigma_{+,U}^{e_\ell}(\phi) - \sigma_{-,U}^{e_\ell}(\phi)}{\sigma_{+,U}^{e_\ell}(\phi) + \sigma_{-,U}^{e_\ell}(\phi)} = \frac{\sigma_{LU}^{e_\ell}(\phi)}{\sigma_{UU}^{e_\ell}(\phi)}.
\end{equation}
At twist two, the leading contribution to the helicity-dependent cross section is the BH-DVCS interference term:
\begin{equation}
    \sigma_{LU}^{e_\ell}(\phi) = e_\ell\mathcal{N}_{\mathcal{I}}\frac{s_{\rm 1,unp}^{\mathcal{I}}(\lambda=+1)\sin\phi}{\mathcal{P}_1(\phi)\mathcal{P}_2(\phi)} + \cdots.
\end{equation}
The leading BSA numerator then contains $\Im\H$, $\Im\E$, and $\Im\Ht$ weighted by $F_1$, $-tF_2/(4M^2)$, and $\xi(F_1+F_2)$, respectively. Proton beam-spin asymmetries are therefore often dominated by $\Im\H$, while retaining weighted sensitivity to $\Im\E$ and $\Im\Ht$~\cite{Guidal:fit08, Moutarde:fit09, Kumericki:2016ehc}. However, because the SVD analysis uses the full pointwise asymmetry, its CFF sensitivity includes both the leading numerator harmonic and the CFF-dependent denominator, so the resulting CFF sensitivity cannot be inferred from $s_{1,\mathrm{unp}}^{\mathcal I}$ alone~\cite{Belitsky2010, Guo:2021gru}.

The beam-charge asymmetry compares unpolarized cross sections measured with opposite lepton charges:
\begin{equation}
    \mathrm{BCA}(\phi)\equiv A_C(\phi) = \frac{\sigma_{UU}^{e_\ell = +1}(\phi) - \sigma_{UU}^{e_\ell = -1}(\phi)}{\sigma_{UU}^{e_\ell = +1}(\phi) + \sigma_{UU}^{e_\ell = -1}(\phi)}.
\end{equation}
Since the BH and DVCS terms are charge even while the interference is charge odd,
\begin{equation}
    \sigma_{UU}^{e_\ell = +1}(\phi) - \sigma_{UU}^{e_\ell = -1}(\phi) = 2\sigma_{UU}^{\mathcal{I}}(\phi),
\end{equation}
where the sign follows the convention $\sigma_{UU}^{e_\ell} = \sigma_{UU}^{\rm BH} + \sigma_{UU}^{\rm DVCS} + e_\ell\sigma_{UU}^{\mathcal{I}}$~\cite{Belitsky2002, CLAS:2021gwi}. At twist two,
\begin{equation}
    A_C(\phi) = \frac{\mathcal{N}_{\mathcal{I}}\qty[c_{\rm 0,unp}^{\mathcal{I}} + c_{\rm 1,unp}^{\mathcal{I}}\cos\phi + \cdots]/[\mathcal{P}_1(\phi)\mathcal{P}_2(\phi)]}{\sigma_{UU}^{\rm BH} + \sigma_{UU}^{\rm DVCS}}.
\end{equation}
The leading first cosine coefficient $c_{\rm 1,unp}^{\mathcal{I}}$ contains $\Re\H$, $\Re\E$, and $\Re\Ht$, so BCA provides the real-part complement to BSA, namely, its leading cosine harmonic probes $\Re\mathcal{C}_{\rm unp}^{\mathcal{I}}$, while the leading BSA sine harmonic probes $\Im\mathcal{C}_{\rm unp}^{\mathcal{I}}$. As for BSA, because the SVD uses the full pointwise asymmetry, its CFF sensitivity also includes the BH propagators, the constant interference harmonic, and the CFF-dependent denominator, so it cannot be inferred from $c_{\rm 1,unp}^{\mathcal{I}}$ alone~\cite{Belitsky2010, Guo:2021gru}.

For an unpolarized beam and a longitudinally polarized proton target, the cross section can be similarly decomposed as $\sigma_{U,\Lambda}^{e_\ell}(\phi) = \sigma_{UU}^{e_\ell}(\phi) + \Lambda\sigma_{UL}^{e_\ell}(\sigma)$. The target-spin asymmetry is therefore
\begin{equation}
    \mathrm{TSA}(\phi)\equiv A_{UL}(\phi) = \frac{\sigma_{U,+}^{e_\ell}(\phi) - \sigma_{U,-}^{e_\ell}(\phi)}{\sigma_{U,+}^{e_\ell}(\phi) + \sigma_{U,-}^{e_\ell}(\phi)} = \frac{\sigma_{UL}^{e_\ell}(\phi)}{\sigma_{UU}^{e_\ell}(\phi)}.
\end{equation}
The pure BH contribution cancels from the numerator because it has no longitudinal single-target-spin term at Born level~\cite{Belitsky2002}. At twist two, the leading contribution to the target-polarized cross section is the BH-DVCS interference term:
\begin{equation}
    A_{UL}(\phi) = \frac{e_\ell\mathcal{N}_{\mathcal{I}}s_{\rm 1,LP}^{\mathcal{I}}(\Lambda = +1)\sin\phi/[\mathcal{P}_1(\phi)\mathcal{P}_2(\phi)] + \cdots}{\sigma_{UU}^{e_\ell}(\phi)}.
\end{equation}
The leading TSA numerator then contains all four imaginary CFF components $\Im\H$, $\Im\E$, $\Im\Ht$, and $\Im\Et$. Unlike the unpolarized interference combinantion, $\mathcal{C}_{\rm LP}^{\mathcal{I}}$ contains $\Ht$ with coefficient $F_1$, while $\H$ is weighted by $\xi(F_1+F_2)$. TSA therefore supplies an imaginary-CFF projection that is complementary to BSA and improves sensitivity to $\Ht$-dominated directions~\cite{seder2015longitudinal}. We note that although $\Et$ enters $\mathcal{C}_{\rm LP}^{\mathcal{I}}$, it is multiplied by $-\xi(x_BF_1/2 + tF_2/4M^2)$, so its formal appearance in TSA doesn't imply that it can be precisely determined from this observable alone.

Finally, for longitudinal beam and longitudinal target polarization, the cross section can be decomposed as
\begin{equation}
    \sigma_{\lambda,\Lambda}^{e_\ell}(\phi) = \sigma_{UU}^{e_\ell}(\phi) + \lambda\sigma_{LU}^{e_\ell}(\phi) + \Lambda\sigma_{UL}^{e_\ell}(\phi) + \lambda\Lambda\sigma_{LL}^{e_\ell}(\phi),
\end{equation}
where $\lambda = \pm 1$ and $\Lambda = \pm 1$ denote the beam helicity and longitudinal target polarization, respectively. The double-spin asymmetry is then
\begin{multline}
    \mathrm{DSA}(\phi)\equiv A_{LL}(\phi) \\ = \frac{\sigma_{+,+}^{e_\ell}(\phi) - \sigma_{-,+}^{e_\ell}(\phi) - \sigma_{+,-}^{e_\ell}(\phi) + \sigma_{-,-}^{e_\ell}(\phi)}{\sigma_{+,+}^{e_\ell}(\phi) + \sigma_{-,+}^{e_\ell}(\phi) + \sigma_{+,-}^{e_\ell}(\phi) + \sigma_{-,-}^{e_\ell}(\phi)} = \frac{\sigma_{LL}^{e_\ell}(\phi)}{\sigma_{UU}^{e_\ell}(\phi)}.
\end{multline}
Unlike the single-spin differences defining BSA and TSA, the double-spin difference contains a nonzero pure BH contribution in the leading-order BKM treatment. Its polarized cross-section component is
\begin{equation}
    \sigma_{LL}^{e_\ell}(\phi) = \sigma_{LL}^{\rm BH}(\phi) + \sigma_{LL}^{\rm DVCS}(\phi) + e_\ell \sigma_{LL}^{\mathcal{I}}(\phi),
\end{equation}
and the longitudinally polarized interference contribution has the harmonic structure
\begin{equation}
    \sigma_{LL}^{\mathcal{I}}(\phi) = \mathcal{N}_{\mathcal{I}} \frac{c_{\rm 0,LP}^{\mathcal{I}}(\lambda\Lambda = 1) + c_{\rm 1,LP}^{\mathcal{I}}(\lambda\Lambda = 1)\cos\phi + \cdots}{\mathcal{P}_1(\phi)\mathcal{P}_2(\phi)}.
\end{equation}
The interference contribution therefore contains all four real CFF components $\Re\H$, $\Re\E$, $\Re\Ht$, and $\Re\Et$, so DSA supplies sensitivity to the real longitudinal-polarization combination $\Re\mathcal{C}_{\rm LP}^{\mathcal{I}}$. Among these, DSA should most improve sensitivity to $\Re\Ht$ for the same reason TSA most improves sensitivity to $\Im\Ht$. However, unlike the leading BSA and TSA numerators, this information is mixed with the pure BH and DVCS contributions. For the present analysis, the full pointwise DSA consequently probes a different combination of real CFF directions than the unpolarized observables while retaining the correlations introduced by its BH, interference, DVCS, and denominator contributions. 

Together, these observables provide complementary but overlapping projections of the eight-dimensional CFF space. Their leading harmonics indicate which real or imaginary CFF combinations are expected to dominate, but they do not themselves determine how many independent directions are locally identifiable, as the full observables contain kinematic weights, bilinear DVCS terms, and CFF-dependent denominators. We therefore quantify their combined local sensitivity using the Jacobian and singular-value analysis developed in the next section.

\section{Methodology}
\label{sec:methodology}

In this section, we describe the local diagnostic used to determine which DVCS observables most strongly constrain the CFF extraction problem. We first formulate the BKM model as a forward map from CFFs to azimuthal-angle dependent observables, then use the Jacobian and its singular-value spectrum to quantify the local rank and stability of each observable subset.

\subsection{Forward model and observables}

The BKM model may be regarded as a forward map
\begin{equation}
    f(\mb{x},\mb{p}(\mb{x})),
\end{equation}
where
\begin{equation}
    \mb{x} \equiv (x_B,Q^2,t)
\end{equation}
denotes the kinematic point and
\begin{equation}
    \mb{p}
    =
    \left(
    \Re \H,\Re \E,\Re \widetilde{\H},\Re \widetilde{\E},
    \Im \H,\Im \E,\Im \widetilde{\H},\Im \widetilde{\E}
    \right)
\end{equation}
is the eight-component real CFF vector at that kinematic point. For each input pair $(\mb{x},\mb{p})$, the model predicts the azimuthal-angle dependence of the DVCS observables (XS$(\phi)$, BSA$(\phi)$, BCA$(\phi)$, DSA$(\phi)$, TSA$(\phi)$). In a local extraction, the kinematics are fixed at some $\mb{x}_0$, and the CFF vector $\mb{p}$ is adjusted until the predicted observables agree with the measured data over a set of sampled $\phi$ values. Since not all observables may be available or included in a given extraction, the stability of the extracted CFFs can depend strongly on the chosen observable subset. This work aims to develop diagnostics to determine which subsets of the five DVCS observables provide the strongest local constraints on the eight CFF components, as well as kinematic dependence of extraction performance.

For a chosen subset $S$ of DVCS observables, we write the restricted forward map as $f_S(\mb{x},\mb{p})$, where the output vector contains all predicted values of the observables in $S$ over the sampled $\phi$ points. For example, if $S = \{\mathrm{BSA},\mathrm{DSA}\}$, then $f_S$ contains the predicted BSA and DSA values at each sampled angle. If $N_\phi$ $\phi$ points and $N_{\rm obs} = |S|$ observables are considered, outputs of $f_S$ lie in $\mathbb{R}^{N_{\rm obs} \times N_\phi}$.

\subsection{Pseudodata generation}
We carry out our analysis on pseudodata generated throughout the kinematic grid. Specifically, we consider 20 evenly spaced values $0.25 \leq x_B \leq 0.45$ and 20 evenly spaced values $0.10 \leq |t| \leq 0.60 \,\,\text{GeV}^2$, fixing $Q^2 = 2.5 \,\text{GeV}^2$ and $k=5.75 \, \text{GeV}$ for simplicity. These values achieve rough consistency with experimental data from the CLAS experiments conducted at JLab~\cite{defurne2017glimpse,georges2022deeply,JeffersonLabHallA:2015dwe} while remaining in the twist-two regime. Any points not satisfying the kinematic limits
\begin{equation}
    x_B \geq\frac{Q^2}{2Mk}, 
\end{equation}
and 
\begin{equation}
    |t| \geq \frac{Q^2 \left( 2 - 2x_B + \frac{x_B^2 M^2}{Q^2} - 2 \sqrt{1 - x_B + \frac{x_B^2 M^2}{Q^2}} \right)}{2 - 2x_B + \frac{4x_B^2 M^2}{Q^2}}\,,
\end{equation}
were discarded, leaving 347 total points. 

At each point, truth CFFs were generated using the KM-15 model~\cite{Kumericki:2015lhb}, and observable pseudodata were then obtained through evaluation of the BKM model for $N_\phi =40$ evenly spaced $\phi$ angles ranging from 0 to 360 degrees. Any $\phi$ points producing negative values of the unpolarized cross section XS were discarded. For each observable-$\phi$ point $a$ (e.g. XS($\phi=30^{\circ}$)), we introduce Gaussian noise centered at the true BKM value of width $\varepsilon_a$. To determine the per point uncertainties $\varepsilon_a$, we use a relative floor of 0.03 for XS, an absolute floor of 0.01 $\rm nb/GeV^4$ for BSA, and an absolute floor of $0.02$ $\rm nb/GeV^4$ for BCA, TSA, and DSA.

\begin{comment}
    \begin{table}[t]
    \centering
    \setlength{\tabcolsep}{12pt}
    \caption{Relative and absolute floors used to generate uncertainties for each observable-$\phi$ point $a$, chosen based on the observation that the relative term dominates for the unpolarized cross section whereas absolute terms dominate for the asymmetries. \label{tab:uncertainties}}
    \begin{ruledtabular}
    \begin{tabular}{ccc}
         Observable & Relative & Absolute ($\mathrm{nb/GeV^4}$)  \\ \hline
         XS & 0.03 & 0.00 \\ 
         BSA & 0.00 & 0.01 \\ 
         BCA, TSA, DSA & 0.00 & 0.02 \\
    \end{tabular}
    \end{ruledtabular}
\end{table}
\end{comment}
\subsection{Jacobian and SVD diagnostics}

For local extractions, the degree to which the CFFs can vary while producing nearly identical observables can be studied by linearizing the forward map around a reference CFF point $\mb{p}_0$. Specifically, for sufficiently small variations $\Delta \mb{p}$, we have
\begin{equation}
    \Delta f_S \approx J_S \Delta \mb{p},
\end{equation}
where
\begin{equation}
    J_S = \pdv{f_S}{\mb{p}}\eval_{\mb{p}=\mb{p}_0} \in \mathbb{R}^{(N_{\rm obs} \times N_\phi) \times 8}
\end{equation}
is the Jacobian of the chosen observable subset with respect to the eight CFF components.

In this study, we compute $J_S$ numerically using central finite differences, taking $\mb{p}_0$ to be the KM-15 generated CFF. For each CFF component $p_i$, we perturb the reference vector $\mb{p}_0$ in the $i$-th direction and estimate
\begin{equation}
    (J_S)_{ai} \approx \frac{(f_S)_a(\mb{x}_0,\mb{p}_0+\delta p_i \hat{\mb{e}}_i) - (f_S)_a(\mb{x}_0,\mb{p}_0-\delta p_i \hat{\mb{e}}_i)}{2\delta p_i},
\end{equation}
where $a$ again labels the output observable-$\phi$ point and the step size is taken to be $\delta p_i = 10^{-3} \cdot\max\{1,|(\mb{p}_0)_i|\}$. Additionally, to nondimensionalize the Jacobian and account for differing numerical scales among the observables and CFFs, we work with the whitened Jacobian
\begin{equation}
    A_S = WJ_SS \, ,
\end{equation}
where $W = \text{diag}(\{1 / \varepsilon_a\})$ is the $(N_{\rm obs} \times N_\phi)$ by $(N_{\rm obs} \times N_\phi)$ matrix of inverse observable uncertainties and $S = \text{diag}(s_1,\dots,s_8)$ is the diagonal matrix of estimated CFF numerical scales. For simplicity, we initially take $s_4=s_8 = 150.0$ to account for the known tendency of $\Et$ to vary on much larger scales, leaving the other $s_i$ fixed at unity. We opt, however, to keep the scales $s_i$ as parameters of the study and, in Section \ref{sec:improvements}, we discuss how better estimates of CFF scales can be used to improve the diagnostic process. Denoting the rescaled CFFs as $q_i = p_i / s_i$ and uncertainty-normalized observables as $(\widetilde{f}_S)_a = (f_S)_a / \varepsilon_a$, we equivalently have
\begin{equation}
    (A_S)_{ai} = \pdv{(\widetilde{f}_S)_a}{q_i} \,,
\end{equation}
and 
\begin{equation}
    \Delta \widetilde{f}_S \approx A_S \Delta \mb q \,.
\end{equation}

We then perform the singular value decomposition
\begin{equation}
    A_S = U\Sigma V^T,
\end{equation}
where $U,V$ are unitary matrices and the upper left block of $\Sigma$ takes the form $\mathrm{diag}\left(\sigma_1\geq \sigma_2\geq \cdots \geq \sigma_8\geq 0\right)$, with all other entries vanishing. 
The right singular vectors of $V$ define directions in the CFF space. If 
\begin{equation}
    \Delta \mb{q}=\alpha \mb{v}_i,
\end{equation}
where $\mb{v}_i$ is the $i$-th column of $V$, then the corresponding observable variation satisfies
\begin{equation}
    \norm{\Delta \widetilde{f}_S}\approx \sigma_i \norm{\alpha}.
\end{equation}
Consequently, for a fixed error tolerance in the observables, the allowed variation in the CFFs along the singular direction $\mb{v}_i$ scales as $1/\sigma_i$. Directions associated with small singular values can therefore change substantially in CFF space while producing only weak changes in the predicted observables.

We consider five metrics to analyze the singular value distribution of the whitened Jacobian $A_S$. The effective rank $r_{\rm{eff}}$, defined as the number of singular values $\sigma_k$ satisfying
\begin{equation}
    \frac{\sigma_k}{\sigma_1} > \tau , 
\end{equation}
where the tolerance $\tau$ is taken to be $10^{-3}$, and the effective condition number, defined as
\begin{equation}
    \kappa_{\mathrm{eff}} \equiv \frac{\sigma_1} {\sigma_{r_{\mathrm{eff}}}},
\end{equation}
provide means for assessing the invertibility and stability of the collective 8 CFF inverse problem. The effective rank counts the number of well constrained singular directions, and hence provides an estimate of the number of CFFs recoverable by the aforementioned numerical inversion process. Of the directions considered \textit{visible}, in the sense that their corresponding singular values contribute to the effective rank, the effective condition number determines the relative constraint between the most and least visible directions. Observable subsets and kinematic points with full effective rank and relatively balanced singular values are expected to provide stronger local constraint on the CFF extraction problem.

The two aforementioned metrics are potentially sensitive to the chosen tolerance $\tau = 10^{-3}$. We thus additionally consider the stable rank
\begin{equation}
    r_{s} \equiv \frac{1}{\sigma_1}\sum_{k=1}^8 \sigma_k, \label{eq:stable_rank_def}
\end{equation}
which serves as a continuous analog of the effective rank and remains independent of a chosen tolerance $\tau$. 

To study constraint of individual CFFs, we consider two additional metrics. The first is the visibility of the $i$-th CFF, defined as
\begin{equation}
    \mathcal{V}_i \equiv \sum_{\sigma_k/\sigma_1 > \tau}V_{ik}^2.
\end{equation}
Equivalently, if $W =\text{span} \{v_k\}_{k=1}^{r_{\rm eff}}$ is the subspace generated by visible singular directions, then $\mathcal{V}_i = \norm{\text{proj}_{W} \text{\textbf{e}}_i}^2$ measures the component of the $i$-th CFF (represented as the $i$-th standard basis vector) lying along $W$. It may hence be interpreted as a probability that the $i$-th CFF will be strongly constrained by local extractions. We similarly define the constraint strength of the $i$-th CFF by the weighted sum
\begin{equation}
    \mathcal{S}_i \equiv \sum_{k=1}^8 \sigma_k^2V_{ik}^2. \label{eq:constraint_strength_def}
\end{equation}
While Eq.~\eqref{eq:constraint_strength_def} illustrates the relationship between $\mathcal{S}_i$ and the singular values of $A_S$, we equivalently have
\begin{equation}
    \mathcal{S}_i = \norm{(A_S)_{*k}}^2= \norm{\pdv{(\widetilde{f}_S)}{q_i}}^2, \label{eq:S_i_as_col_norm}
\end{equation}
which provides an immediate way to compute $\mathcal{S}_i$ bypassing SVD, as well as a clear interpretation for the metric. From Eqs.~\eqref{eq:stable_rank_def} and~\eqref{eq:S_i_as_col_norm}, it is apparent that $r_S$ and $\mathcal{S}_i$ are continuous functions in the entries of $A_S$. We note that such continuous metrics are preferred due to their resilience to slight changes in the whitening scheme mentioned earlier, most notably the choice of CFF scales.

At each kinematic point selected in section B, we compute the whitened Jacobian $A_S$ for all nonempty subsets $S\subseteq\{\mathrm{XS},\mathrm{BSA},\mathrm{BCA},\mathrm{DSA},\mathrm{TSA}\}$ and the corresponding metrics stated above.

\subsection{CFF extraction}
Of the 347 points sampled, we identify 180 points satisfying $x_B \in [0.25,0.40]$ and $-t \in [0.30,0.60]$ which showcased variation in the aforementioned metrics between subsets. At each point, we perform an 8 CFF simultaneous extraction for each of the 31 nonempty observable subsets (in particular, the effective rank was constant for several subsets outside this range and hence unsuitable for comparison against extractions). The CFFs were extracted via repeated L-BFGS minimization of a whitened least-squares objective, which consisted only of terms corresponding to the observables considered. At each point and for each subset, the numerical inversion process was repeated for 200 replicas. The extraction hyperparameters are provided in this study's GitHub repository~\cite{ranjan_dvcs_jacobian_code_2026}.

Let $\bar{\hat{p}}_i$ be the mean predicted value and $\rm Var[\hat{p}_i]$ be the variance in predicted value of the $i$-th CFF over the 200 replicas of a local extraction. We assess extraction performance for the $i$-th CFF via the scale-normalized quadrature sum of the bias and standard deviation over replicas, 
\begin{equation}
    \delta^2_i \equiv \frac{[\bar{\hat{p}}_i - (\mb{p}_0)_i]^2+\rm{Var} [\hat{p}_i]}{s^2_i},
\end{equation}
and the overall extraction quality via the sum
\begin{equation}
    \Delta^2 \equiv \sum_i \delta^2_i.
\end{equation}
Aggregating results across all subsets and kinematic points, we compare the per-CFF metrics $\mathcal{V}_i$ and $\mathcal{S}_i$ against $\delta^2_i$ and global metrics $r_{\rm eff}$, $\kappa_{\rm eff}$, and $r_s$ against $\Delta^2$. We note here that the global metric $\Delta^2$ weights different CFFs according to the predetermined scales $s_i$, which are a parameter of the study. 

\begin{comment}
    \begin{table*}[t]
\caption{\label{tab:full-subset-observable-contributions}Ratio $\bar{\xi}_{\mathcal{O},i}/\bar{\eta}_{\mathcal{O},i}$ for each observable $\mathcal{O}$ and CFF $i$. The quantities $\xi_{\mathcal{O},i}$ and $\eta_{\mathcal{O},i}$ are each averaged over the kinematic grid before their ratio is formed. Negative values indicate agreement between the predicted and observed direction of the effect of including $\mathcal{O}$ and can be found in 36 of the 40 entries below.}
\begin{ruledtabular}
\begin{tabular}{lrrrrrrrr}
$\mathcal{O}$ & \multicolumn{1}{c}{$\Re \,\mathcal{H}$} & \multicolumn{1}{c}{$\Re \,\mathcal{E}$} & \multicolumn{1}{c}{$\Re \,\widetilde{\mathcal{H}}$} & \multicolumn{1}{c}{$\Re \,\widetilde{\mathcal{E}}$} & \multicolumn{1}{c}{$\Im \,\mathcal{H}$} & \multicolumn{1}{c}{$\Im \,\mathcal{E}$} & \multicolumn{1}{c}{$\Im \,\widetilde{\mathcal{H}}$} & \multicolumn{1}{c}{$\Im \,\widetilde{\mathcal{E}}$} \\ \hline
$\mathrm{XS}$ & $-0.539$ & $-4.399$ & $-0.923$ & $-0.540$ & $-2.295$ & $-70.928$ & $-1.177$ & $-0.245$ \\
$\mathrm{BSA}$ & $-0.935$ & $-6.880$ & $-2.208$ & $-0.696$ & $-0.576$ & $0.012$ & $-4.095$ & $0.150$ \\
$\mathrm{BCA}$ & $-2.928$ & $-0.500$ & $-2.429$ & $-21.158$ & $-88.304$ & $-4626.167$ & $-4.113$ & $-1.274$ \\
$\mathrm{TSA}$ & $-15.052$ & $-108.760$ & $-47.193$ & $-6.590$ & $-19.059$ & $13.187$ & $-6.577$ & $7.160$ \\
$\mathrm{DSA}$ & $-137.009$ & $-181.547$ & $-18.691$ & $-32.433$ & $-394.595$ & $-10644.093$ & $-10.299$ & $-3.438$ \\
\end{tabular}
\end{ruledtabular}
\end{table*}
\end{comment}

\section{Results and discussion}
\label{sec:results}

We find that the constraint strength metric $\mathcal{S}_i$ provides a crude means for answering the following questions:
\begin{enumerate}
    \item Given data on a fixed subset of observables at various $\phi$-points, and a target CFF $p_i$, where in the kinematic grid is $p_i$ expected to be well constrained by the local extraction process described in Section \ref{sec:methodology}? 
    \item Given a fixed kinematic point $\mb x_0$ and target CFF $p_i$, which observable subsets are expected to provide strong constraint on $p_i$ via a local extraction at $\mb x_0$?
\end{enumerate}

For the remaining metrics considered, we do not report consistent utility, and in fact note that each of them was on aggregate a poorer indicator of extraction performance than the number of observables used (which is entirely independent from kinematics). 

\begin{figure}
    \centering
    \includegraphics[width=\linewidth]{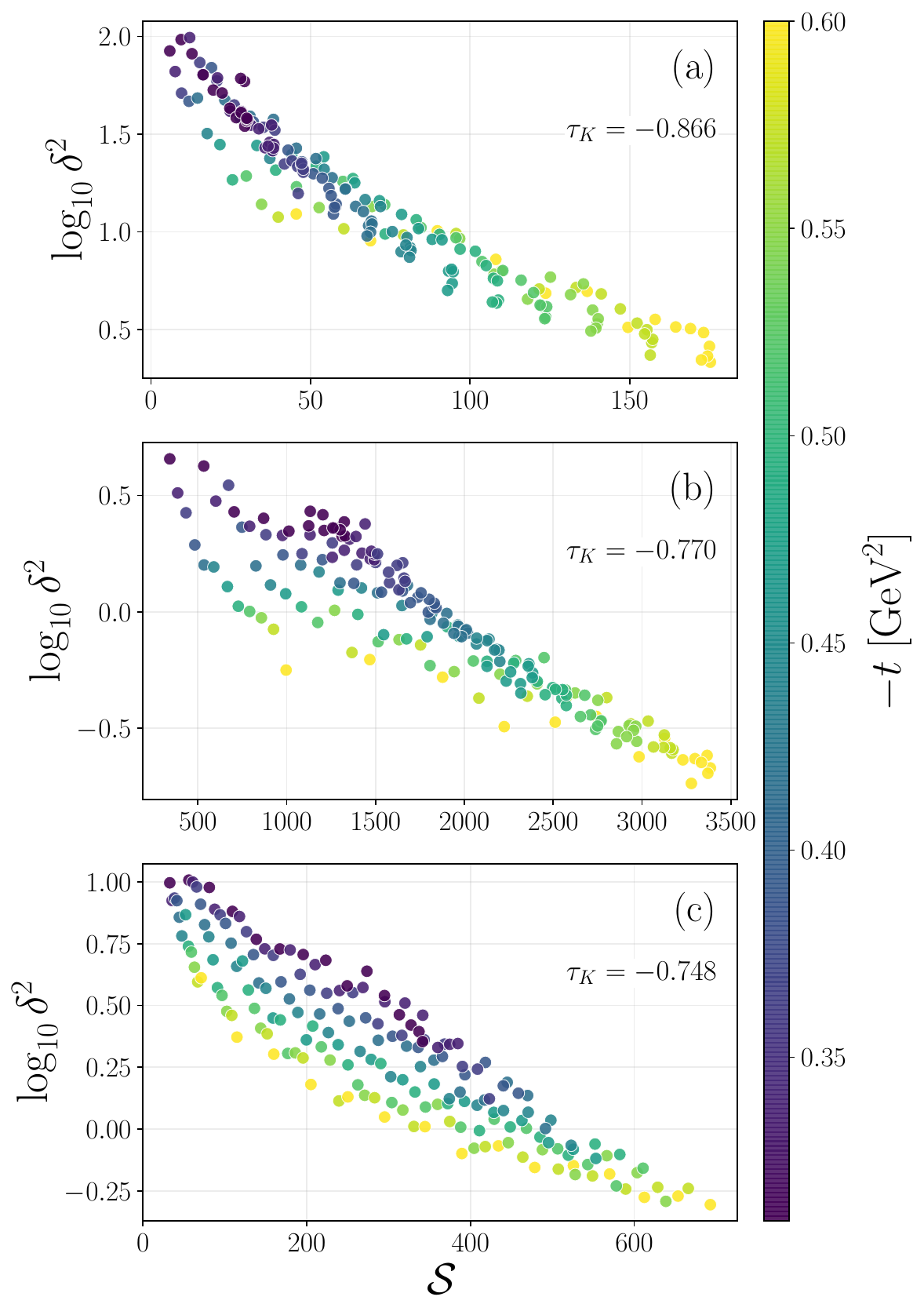}
    \caption{Extraction performance $\log \delta^2$ against constraint strength $\mathcal S$ for (a) $\Im \E$ using \{XS,BSA,BCA,TSA,DSA\}, (b) $\Im \H$ using \{XS,BSA\}, and (c) $\Im \Ht$ using \{XS,BSA,BCA\}. Each point corresponds to a specific kinematic point, colored according to its value of $-t$, where a local extraction using the specified subset of observables was performed. General negative correlations are seen, with data points appearing in distinct kinematic strands. The plots suggest that, within the kinematic regime considered, extraction error decreases, and hence CFF recoverability increases, when $-t$ increases.}
    \label{fig:fixed_subset_delta_v_S}
\end{figure}

\begin{figure}
    \includegraphics[width=\linewidth]{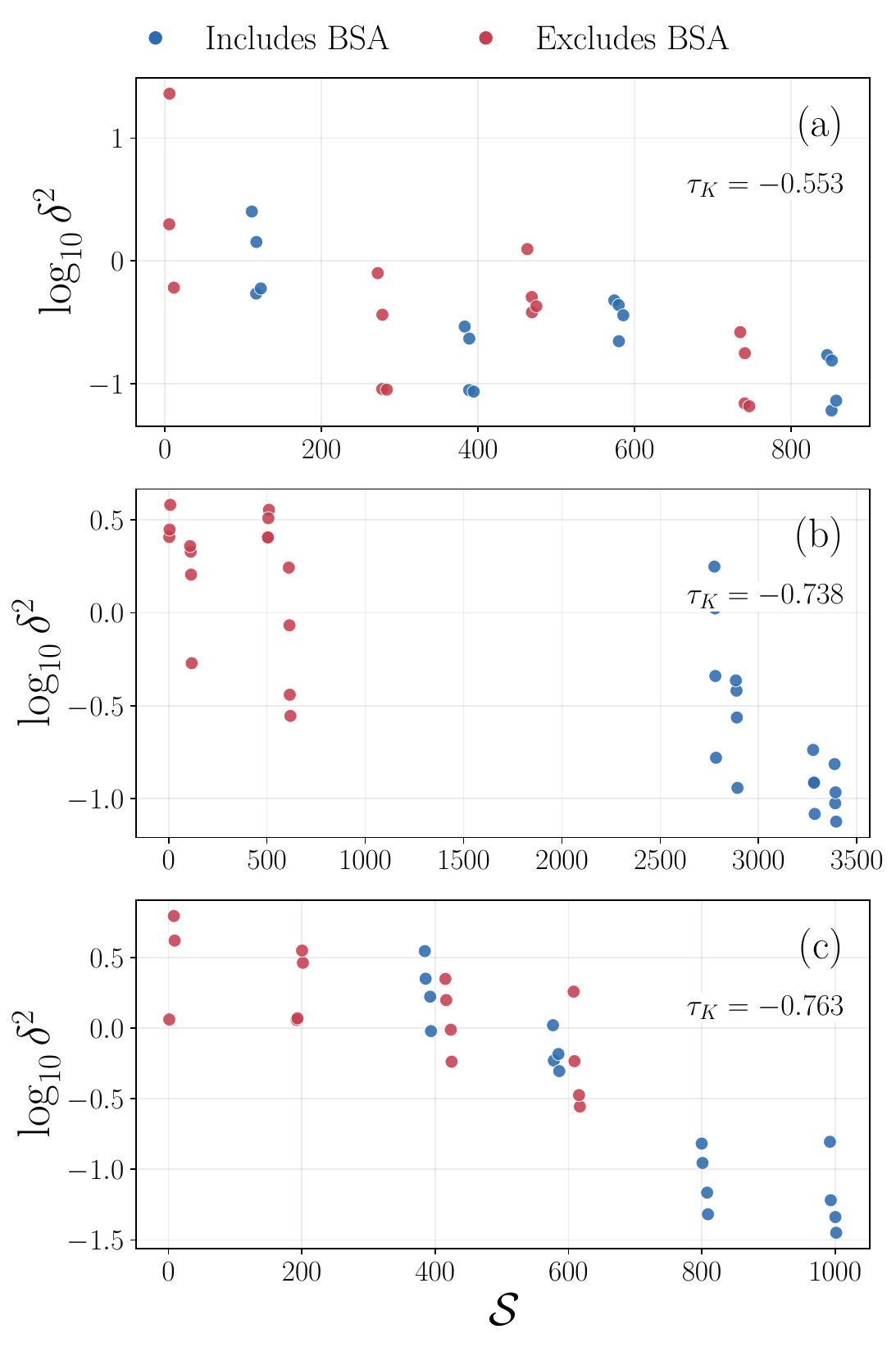}
    \caption{Extraction performance $\log_{10}\delta^2$ against constraint strength $\mathcal{S}$ for (a) $\Re \H$ at $(x_B,-t) = (0.345,0.363\,\text{GeV}^2)$, (b) $\Im \H$ at $(x_B,-t) = (0.397,0.600\,\text{GeV}^2)$, and (c) $\Im \widetilde{\H}$ at $(x_B,-t) = (0.387,0.521\,\text{GeV}^2)$. Each point corresponds to a specific observable subset used for a local 8 CFF extraction and is colored according to whether or not it contains the beam spin asymmetry BSA. A general negative correlation can be seen, indicating that the constraint strength can account for variation in extraction performance due to observables used. In accordance with theoretical predictions, subsets including BSA tended to result in stronger extraction performance for the imaginary components. This is evidenced by the more distinct (vertical) divisions between red and blue points in plots (b) and (c).}
    \label{fig:fixed_kinematic_delta_vs_S}
\end{figure}

Figure \ref{fig:fixed_subset_delta_v_S} displays examples of negative correlations between the constraint strength $\mathcal{S}$ and extraction error $\log_{10}\delta^2$ across kinematic points with the target CFF and observable subset held fixed. For each such plot, we evaluate the Kendall correlation coefficient $\tau_K$, and for each target CFF we report the average coefficient $\langle\tau_K \rangle _S$ across all 31 subsets in the first row of Table~\ref{tab:baseline-kendall-correlations}. Similarly, Figure \ref{fig:fixed_kinematic_delta_vs_S} displays examples of negative correlations found between $\mathcal{S}$ and $\log_{10}\delta^2$ across subsets with the target CFF and kinematic point held fixed. The second row in Table~\ref{tab:baseline-kendall-correlations} then reports the average Kendall correlation coefficient $\langle\tau_K \rangle _{\mb x}$ taken over the kinematic grid by target CFF. We find negative correlations in all cases except for $\Im \E$ in the latter case, indicating that the constraint strength $\mathcal S$ may offer a crude means for gauging variation in CFF extraction performance due to both kinematics and available observable data. 

\begin{table*}[t]
\caption{\label{tab:baseline-kendall-correlations} Average Kendall correlation coefficients $\tau_K$ between constraint strength $\mathcal S$ and $\log_{10}\delta^2$. In the first row, the correlation is evaluated across the 180 kinematic points for each fixed observable subset, as in Figure~\ref{fig:fixed_subset_delta_v_S}, and then averaged with equal weight over all 31 nonempty subsets. In the second row, the correlation is evaluated across the 31 subsets at each fixed kinematic point, as in Figure~\ref{fig:fixed_kinematic_delta_vs_S} and then averaged with equal weight over all 180 points. The third row gives the kinematic correlation for $S=\{\mathrm{XS},\mathrm{BSA}\}$. Negative values indicate that greater constraint strength tends to accompany smaller extraction error.}
\begin{ruledtabular}
\begin{tabular}{lcccccccc}
 & $\Re \H$ & $\Re\E$ & $\Re \Ht$ & $\Re \Et$ & $\Im \H$ & $\Im \E$ & $\Im \Ht$ & $\Im \Et$ \\ \hline
$\langle\tau_K \rangle _S$ & $-0.058$ & $-0.345$ & $-0.359$ & $-0.760$ & $-0.660$ & $-0.390$ & $-0.373$ & $-0.513$ \\
$\langle\tau_K \rangle _{\mb x}$ & $-0.522$ & $-0.209$ & $-0.496$ & $-0.221$ & $-0.661$ & $0.404$ & $-0.637$ & $-0.208$ \\
$\tau_{K}(\{\mathrm{XS},\mathrm{BSA}\})$ & $-0.004$ & $-0.146$ & $-0.390$ & $-0.773$ & $-0.770$ & $-0.752$ & $-0.670$ & $-0.557$ \\
\end{tabular}
\end{ruledtabular}
\end{table*}

\color{black}

To assess the influence of an observable on the constrainability of a given CFF we proceed as follows. Fix an observable $\mathcal O$. Let $B \subset$ \{XS, BSA, BCA, TSA, DSA\}$\backslash \{\mathcal O\}$ be a baseline subset of observables not containing $\mathcal O$, and define $B^+_{\mathcal O} \equiv B \, \cup \, \{\mathcal O\}$. At a kinematic point $\mb x$, the error $\delta^2_i$ in CFF $i$ obtained from a local extraction utilizing an arbitrary observable subset $S$ is denoted $\delta^2_{i,S}(\mb x)$. Similarly, the predicted constraint strength $\mathcal S$ for CFF $i$ at $\mb x$ given observables $S$ is $\mathcal S_{i,S} (\mb x)$. We assess the predicted improvement in constraint of CFF $i$ due to inclusion of observable $\mathcal O$ via the ratio
\begin{equation}
\eta_{B,\mathcal O,i} (\mb x) \equiv \log_{10} \frac{\mathcal S_{i,B^+_{\mathcal O}}(\mb x)}{\mathcal S_{i,B}(\mb x)},
\end{equation}
and the actual improvement in error via
\begin{equation}
\xi_{B,\mathcal O,i} (\mb x) \equiv \log_{10} \frac{\delta^2_{i,B}(\mb x)}{\delta^2_{i,B^+_{\mathcal O}}(\mb x)}.
\end{equation}
Note $\eta_{B,\mathcal O,i} (\mb x)$ is by the definition of $\mathcal S$ strictly nonnegative, with larger values indicating that inclusion of observable $\mathcal O$ is predicted to heavily improve extraction of CFF $i$ at $\mb x$. Positive values of $\xi_{B,\mathcal O,i} (\mb x)$ indicate that inclusion of $\mathcal O$ actually improved (i.e. decreased) extraction error in CFF $i$ at point $\mb x$, relative to the baseline subset, which is the expected behavior. 

\begin{figure*}
    \centering
    \includegraphics[width=\linewidth]{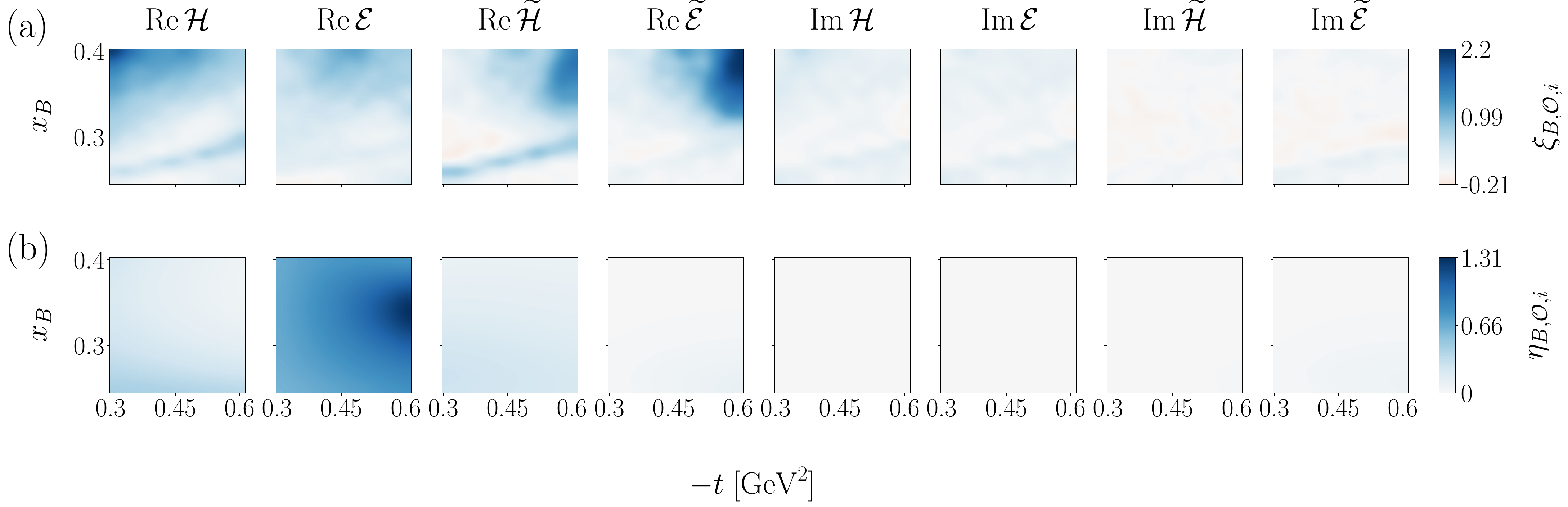}
    \caption{(a) $\xi_{B,\mathcal O,i} (\mb x)$ and (b) $\eta_{B,\mathcal O,i} (\mb x)$ for $\mathcal{O}= \rm BCA$ over the kinematic grid by CFF $i$. The plots were obtained via bicubic interpolation of data for the 180 sampled kinematic points. Bluer values in (a) reflect stronger reductions in error due to inclusion of BCA in extractions, and redder values in (b) indicate greater expected improvements based on the constraining strength metric $\mathcal{S}$. The results are consistent with the theoretical prediction that BCA probes real parts of the four CFFs.}
    \label{fig:xi_eta_heatmaps}
\end{figure*}

Figure~\ref{fig:xi_eta_heatmaps} plots $\eta_{B,\mathcal O,i} (\mb x)$ and $\xi_{B,\mathcal O,i} (\mb x)$ for $B=$ \{XS, BSA, TSA, DSA\} and $\mathcal O = \rm BCA$. Notably, the plots are consistent with the general theoretical observation from Section \ref{sec:theory} that the leading contribution of BCA is found in the real parts of CFFs. To obtain an aggregate characterization of the utility of observable $\mathcal O$ in constraining CFF $i$, we first take kinematic averages $\xi_{B,\mathcal O,i} \equiv \langle\xi_{B,\mathcal O, i} (\mb x)\rangle_{\mb x}$ and $\eta_{B,\mathcal O,i} \equiv\langle\eta_{B,\mathcal O,i}(\mb x) \rangle_{\mb x}$. We then perform a second averaging, with equal weight, over the 15 possible baseline subsets $B$, to obtain $\xi_{\mathcal O,i} \equiv \langle \xi_{B,\mathcal O,i}\rangle_B$ and $\eta_{\mathcal O,i} \equiv \langle \eta_{B,\mathcal O,i}\rangle_B$. 

We find that the table $\xi_{\mathcal{O},i}$ is  consistent with several of the theoretical predictions from Section~\ref{sec:theory} and that the table $\eta_{\mathcal{O},i}$ of predictions often accounts qualitatively for the same behaviors. We highlight a few in particular, and present the complete tables in this study's GitHub repository~\cite{ranjan_dvcs_jacobian_code_2026}.
\begin{comment}
   \begin{itemize}
    \item XS offer sensitivity to all CFFs, and especially the real parts
    \item TSA offers sensitivity to imaginary components, in particular $\Im \Ht$
    \item BSA offers sensitivity to imaginary parts, except possibly $\Im \Et$
    \item BCA offers sensitivity to real parts, except possibly $\Re \Et$
    \item DSA offers greater sensitivity to real parts than imaginary parts
\end{itemize} 
\end{comment}

We compare predicted and realized effects of groups of observables on groups of CFFs by averaging over corresponding entries in the tables $\eta_{\mathcal O,i}$ and $\xi_{\mathcal O,i}$ respectively, then exponentiating in base 10. We choose to exponentiate because the aforementioned quantities are already logarithmic in the raw improvement ratios. Averaging then the former quantities and exponentiating thus amounts to taking a geometric mean of the raw ratios. More formally, for a set $G$ of observable-CFF entries $(\mathcal O,i)$, we define the
squared-error reduction factor \(F_\delta(G)\) and the constraint-strength
increase factor \(F_{\mathcal S}(G)\) by
\begin{align}
F_\delta(G)
&\equiv 10^{\frac{1}{|G|}\sum_{(O,i)\in G}\xi_{O,i}}, \\
F_{\mathcal S}(G)
&\equiv 10^{\frac{1}{|G|}\sum_{(O,i)\in G}\eta_{O,i}}.
\end{align}
We emphasize that these averages are \emph{not} characterizing the value of including the entire set of observables appearing in elements of $G$ to each of the CFFs in $G$. Rather, they characterize how augmenting an aribtrary baseline set with a single observable in $G$ will on average affect the CFFs in $G$. For example, if $G =\{\rm{BSA}, \rm{TSA}\} \times \{\Im \H, \Im \Ht\}$, then \(F_\delta=2\) means augmenting a relevant baseline set with either BSA or TSA on average resulted in a reduction in $\delta^2$ by a factor of 2 for the CFFs $\Im \H$ and $\Im \Ht$. 

Within the sampled kinematic region, adding XS reduced the squared
extraction error on average for each of the eight CFF components.
The reduction factor was \(2.00\) for the four real components in the
XS row and \(1.55\) for the four imaginary components in the same row.
For BCA, the clearest agreement with the expectations of Section~\ref{sec:theory}
occurred for \(\Re\mathcal H\) and
\(\Re\widetilde{\mathcal H}\). The two BCA entries for
these components gave \(F_\delta=3.85\), compared with \(2.33\) for
the eight entries obtained by holding the two components fixed and
averaging over the XS, BSA, TSA, and DSA rows. The corresponding
values of \(F_{\mathcal S}\) were \(3.39\) and \(1.87\). DSA also favored the
real sector, with both \(\xi\) and \(\eta\) attaining their largest
values in the DSA row for \(\Re\Ht\). For instance, for $\Re \Ht$ vs $\Re \H$, $F_\delta$ was 8.83 vs 2.86 and $F_{\mathcal S}$ was 1.50 vs 1.06. 

For \(\Im\mathcal H\) and
\(\Im\widetilde{\mathcal H}\), the two BSA entries gave
\(F_\delta=6.27\), compared with \(2.17\) for the eight entries for
the same two components in the other four observable rows. The
corresponding values of \(F_{\mathcal S}\) were \(13.00\) and \(1.70\).
Grouping the two single-spin observables together, the four entries
for these same components in the BSA and TSA rows gave
\(F_\delta=6.03\), compared with \(1.57\) for the six entries in the
XS, BCA, and DSA rows. The corresponding values of \(F_S\) were
\(5.85\) and \(1.47\). The individual entries illustrate the
complementary roles of BSA and TSA discussed in Section~\ref{sec:theory}. BSA gave
comparable error reduction factors for \(\Im\H\)
and \(\Im\Ht\) (\(6.79\) and \(5.79\),
respectively), whereas TSA gave a much larger reduction for
\(\Im\Ht\) than for
\(\Im \H\) (\(18.11\) versus \(1.85\)).

Although \(\mathcal E\) enters the leading interference combination
for both BCA and BSA, the large predicted strength gains for this CFF
translated poorly into extraction performance on the sampled grid.
Adding BCA increased the constraint strength for
\(\Re\mathcal E\) by a factor of \(22.3\), while its
squared extraction error fell by only a factor of \(1.22\). Adding
BSA increased the constraint strength for \(\Im\mathcal E\)
by a factor of about \(310\), while its squared extraction error
\emph{increased} by a factor of \(6.94\). The observed error reductions
for \(\widetilde{\mathcal E}\), which is absent from the leading
unpolarized interference combination, were modest for both observables,
with \(F_\delta=1.30\) for its real part with BCA and \(F_\delta=1.11\)
for its imaginary part with BSA.

\color{red}

\begin{comment}
   To compare the two metrics on aggregate, we compute for each observable $\mathcal{O}$ and CFF $i$ the ratio $\overline{\xi_{i,\mathcal O}} / \overline{\eta_{i,\mathcal O}}$ between the averages of $\xi_{i,\mathcal O} (\mb x)$ and $\eta_{i,\mathcal O} (\mb x)$ taken over the kinematic grid. We note that this differs from the average of the pointwise ratios, which is highly sensitive to disparities at individual kinematic points. The values for all observables and CFFs are provided in Table \ref{tab:full-subset-observable-contributions}.
\end{comment}

\color{black}

\section{Variations to the pseudodata study}
\label{sec:improvements}

The pseudodata study detailed in Section \ref{sec:methodology} involved various numerical parameters whose chosen values, at times, may not have not been clearly justified. In this section, we vary several of these parameters and analyze the effects on the utility of the Jacobian diagnostic. 

The earlier analysis is in principle dependent on the chosen truth CFFs (originally sourced from the KM-15 phenomenological fit), which served as a reference point for both evaluation of the Jacobian and computation of bias-dependent metrics such as $\delta^2_i$. To assess sensitivity of the earlier results to the choice of truth CFFs, we repeat the study having introduced slight perturbations to the original KM-15 predicted truth CFFs. Specifically, for each nonzero KM-15 generated truth CFF $(p_0)_i$, we introduce random Gaussian noise of width $\epsilon_i =0.15\cdot (p_0)_i$ to obtain the perturbed truth CFF $p'_i=(p_0)_i + \mathcal N(0,\epsilon_i)$. For CFFs that vanish according to KM-15 predictions, we introduce a Gaussian perturbation with width equal to the median perturbation width taken across nonzero CFFs. For this configuration, we produce a table analogous tables $\xi_{\mathcal O,i}$ and $\eta_{\mathcal O,i}$ and compare them to the baseline results from Section \ref{sec:results}. From the baseline to modified table $\xi_{\mathcal O,i}$, we report a median absolute change across the 40 entries of 2.88 percent, with no changes in the signs of entries. For $\eta_{\mathcal O,i}$, we report a median percentage change of 1.85 percent. For the latter, sign changes are irrelevant because $\eta_{\mathcal O,i}$ is strictly non-negative.

The initial study utilized baseline pseudodata error and sparsity levels suitable for a closure study. This data quality is not, however, reflective of current experiments. We thus repeat the analysis using $N_\phi =24$ and $\phi \in[7.5^\circ,352.5^\circ]$. Additionally, we increase the relative uncertainty for XS to 0.10, the absolute uncertainty for BSA to 0.05, and the absolute uncertainty for BCA, TSA, and DSA to 0.10. These values were chosen as crude upper bounds for the systematic and statistical uncertainties reported in JLab's Hall A data sets~\cite{defurne2017glimpse,georges2022deeply,JeffersonLabHallA:2015dwe} for intermediate $\phi$ angles. We again produce analogous tables $\xi_{\mathcal O,i}$ and $\eta_{\mathcal O,i}$. For the former, we report a median absolute change percent change reltaive to the baseline study of 36.50 percent, with three additional negative entries in the modified table. For the latter, we report a median absolute percent change of 7.36 percent. This suggest that the constraint strength predictions may be less sensitive to large changes in data uncertainty and sparsity than the extraction results.

Since the CFF scales $s_i$ directly enter the whitened Jacobian $A$ and performance metric $\delta^2_i$, the earlier results are in principle a function of the chosen $s_i$. We argue, however, that for the constraint strength $\mathcal{S}_i$, which was the only metric found to offer consistent utility, many of the earlier results are independent of CFF scale. Since $\mathcal{S}_i$ can be computed directly as $\norm{A_{*i}}^2$, whitening simply scales $\mathcal{S}_i$ by $s^2_i$. Similarly, the performance metric $\delta^2_i$ simply scales as $s^2_i$. It follows that the effect of changing $s_i$ on any per-CFF plot of $\delta^2_i$ against $\mathcal{S}_i$ is to introduce a monotonic transformation, to which the Kendall coefficient is known to be invariant.

Other metrics, which incorporate information from multiple columns of the whitened Jacobian, in general depend nontrivially on the chosen $s_i$. In light of this, we propose that the $s_i$ can be used as parameters to improve the pseudodata analysis. We demonstrated earlier that a relatively crude diagnostic may better inform CFF extraction. Stronger constraint on CFFs, in turn, provides better estimates for the numerical scales $s_i$, which can be used to improve the diagnostic itself. We propose that iterating this two-step process while actively updating the $s_i$ to reflect the best estimates may constitute an efficient architecture for constraining CFFs numerically. 

\section{Experimental data and tests}
\label{sec:experimental}

\begin{figure}
    \includegraphics[width=\linewidth]{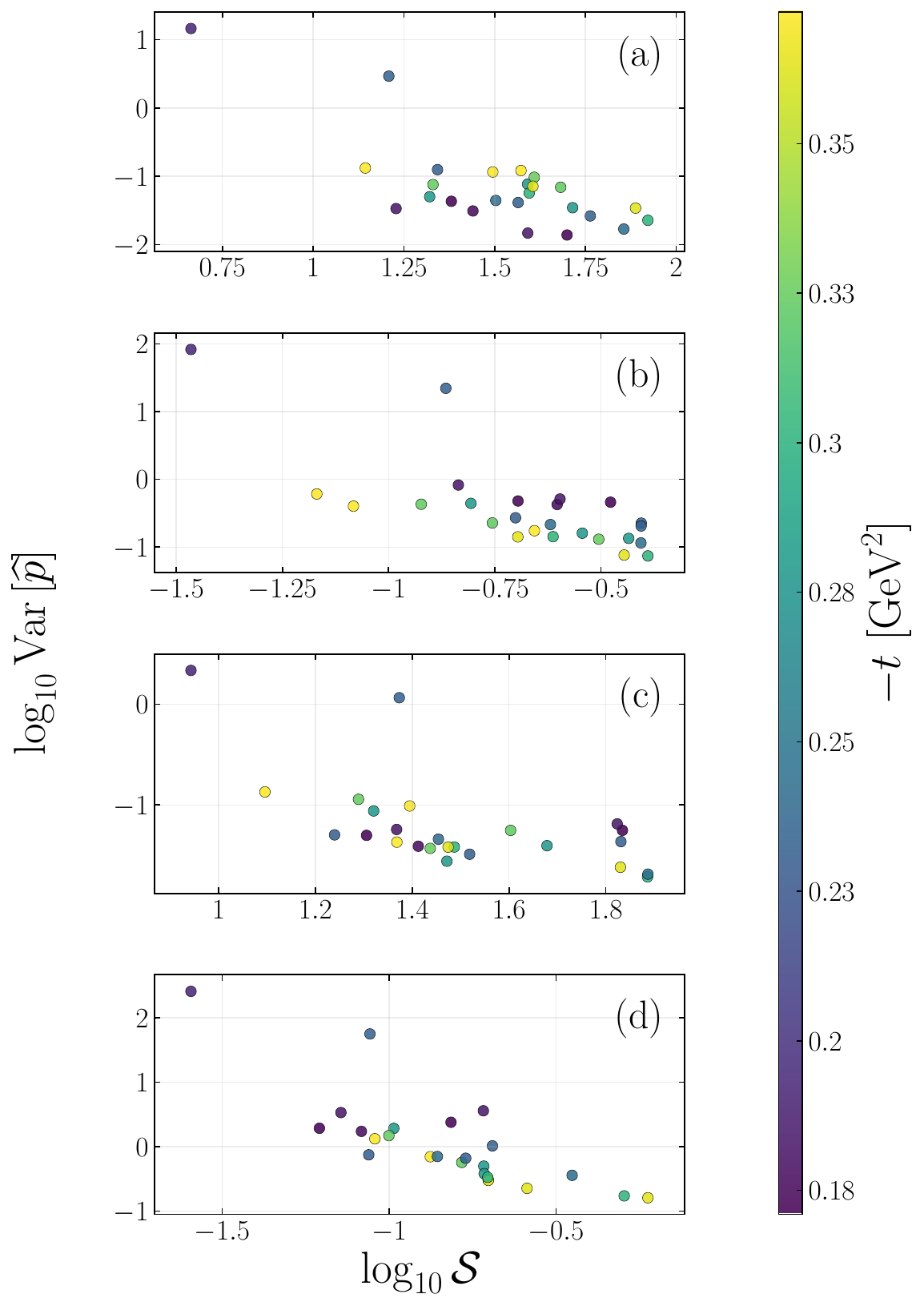}
    \caption{Extraction variance $\log_{10}\rm{Var}[\widehat{p}]$ against constraint strength $\log_{10}\mathcal{S}$ for (a) $\Re \H$, (b) $\Re \E$, (c) $\Im \H$, and (d) $\Im \E$. Each point corresponds to a kinematic point where a local extraction was performed. A general negative correlation is observed, indicating that the constraint strength accounts relatively well for the kinematic dependence of local invertibility.}
    \label{fig:experimental_correlation_5-6}
\end{figure}

Measurements of DVCS span three distinct kinematic regions: the small-$x_B$ collider regime explored at HERA, the intermediate-$x_B$ fixed-target regime explored by HERMES and COMPASS, and the valence-quark region covered primarily at JLab~\cite{Kumericki:2016ehc, Guidal:2013rya}. Among the five observables considered in this work, unpolarized cross sections constitute the largest and most kinematically diverse body of DVCS data, while beam-spin asymmetry is by far the most extensively measured asymmetry~\cite{Kumericki:2016ehc}. Measurements requiring lepton charges or a polarized target are considerably less abundant and occupy much more restricted regions of phase space~\cite{HERMES:2008abz, HERMES:2009cqe, H1:2009wnw, HERMES:2010dsx, CLAS:2006krx, seder2015longitudinal, pisano2015single}.

At small $x_B$, H1 measured the DVCS cross section over $6.5<Q^2<\unit[80]{GeV^2}$, $30<W<\unit[140]{GeV}$, and $|t|<\unit[1]{GeV^2}$, and used electron and positron data to obtain a beam charge asymmetry~\cite{H1:2009wnw}. ZEUS measured the corresponding kinematic dependences for $Q^2>\unit[1.5]{GeV^2}$ and $40<W<\unit[170]{GeV}$~\cite{ZEUS:2008hcd}. These collider measurements provide the principal constraints on the small-$x_B$ behavior and $t$ dependence of the dominant CFF $\H$, but they generally report BH-subtracted DVCS cross sections integrated over $\phi$ rather than the four-fold differential cross section used in this work. COMPASS partly bridges the HERA and JLab regions through its measurement of the $t$ dependence of the DVCS cross section at $\ev{x_B} = 0.056$ and $\ev{Q^2} = \unit[1.8]{GeV^2}$~\cite{COMPASS:2018pup}.

At intermediate $x_B$, HERMES measured beam-spin and beam-charge asymmetries using both electron and positron beams over approximately $0.03<x_B<0.35$ and $1<Q^2<\unit[10]{GeV^2}$~\cite{HERMES:2008abz, HERMES:2009cqe}. The HERMES results remain the principal fixed-target proton measurements of BCA, although they are commonly reported as fitted Fourier amplitudes rather than densely sampled point-by-point functions of $\phi$. HERMES also measured the longitudinal target-spin and beam-target double-spin asymmetries on a polarized hydrogen target~\cite{HERMES:2010dsx}. BCA, TSA, and DSA data are therefore not absent, but they are concentrated in far fewer experiments and kinematics settings than the XS and BSA data.

The most extensive measurements resolved in $(Q^2,x_B,t,\phi)$ in the valence region have been obtained at JLab. Hall A provided high-precision helicity-independent and helicity-dependent cross sections at selected values of $(x_B,Q^2,t)$~\cite{JeffersonLabHallA:2006prd, JeffersonLabHallA:2015dwe, defurne2017glimpse, georges2022deeply}, while CLAS measured cross sections and polarized cross-section differences over $0.10<x_B<0.58$, $1<Q^2<\unit[4.8]{GeV^2}$, and $0.09<-t<\unit[2.0]{GeV^2}$~\cite{CLAS:2015uuo, CLAS:2018bgk}. Beam-spin asymmetries were measured throughout the CLAS $6$-GeV program~\cite{CLAS:2001wjj, CLAS:2007clm, CLAS:2008ahu}, and the first CLAS12 result added more than $2000$ BSA points in $64$ $(x_B,Q^2,t)$ bins, substantially extending the accessible $x_B$ and $Q^2$ ranges~\cite{CLAS:2022syx}. The valence-region coverage of TSA and DSA is considerably more limited, with the principal published proton measurements coming from the CLAS longitudinally polarized-target program~\cite{CLAS:2006krx, seder2015longitudinal, pisano2015single}. The most comprehensive of these measurements reported BSA, TSA, and DSA at common kinematics in approximately $165$ bins of $(Q^2,x_B,t,\phi)$~\cite{pisano2015single}, but no corresponding longitudinally polarized-target measurement from CLAS12 has yet been published.

The experimental tests in this work therefore focus on the two best-populated observable classes, XS and BSA, using three complementary Hall A datasets. The first is the final E00-100 measurement, which reports helicity-independent and dependent cross sections in 588 bins near $x_B=0.36$, with additional coverage near $x_B=0.34$ and $0.39$, and $1.5<Q^2<\unit[2.3]{GeV^2}$~\cite{JeffersonLabHallA:2015dwe}. The second measures the same cross sections at $x_B=0.36$ for three values of $Q^2$ and two incident beam energies, which provides additional information to separate the DVCS and BH-DVCS interference contributions~\cite{defurne2017glimpse}. The third extends the measurement to $x_B=0.36$, 0.48, and 0.60, with $2.7<Q^2<\unit[8.4]{GeV^2}$ and dense coverage in $t$ and $\phi$~\cite{georges2022deeply}. For each dataset, the published helicity-independent and dependent cross sections provide $\sigma_{UU}$ and $\sigma_{LU}$, from which the beam-spin asymmetry is constructed as $A_{LU} = \sigma_{LU}/\sigma_{UU}$.

We follow a process similar to the earlier pseudodata study, though with some important modifications. From the aforementioned studies \cite{defurne2017glimpse,georges2022deeply,JeffersonLabHallA:2015dwe}, we restrict to 74 kinematic points $(Q^2, x_B, -t)$ containing data on $\rm XS(\phi)$ and $\rm BSA(\phi)$ for the 24 $\phi$ angles spaced evenly between 7.5 degrees and 352.5 degrees. At each point, we compute the Jacobian metrics using the same numerical procedures described in Section \ref{sec:methodology} and perform simultaneous 8 CFF extractions with the same parameters as before against the available data. For both the Jacobian whitening procedure and the $\chi^2$ loss function, we utilize per-point uncertainties computed as the quadrature sum of the reported statistical uncertainty and maximum one-sided systematic uncertainty. Since not all kinematic points were attained at the same beam energy $k$, we ensure at each kinematic point that the correct value is used for numeric differentiation during both the preceding Jacobian analysis and the extraction process. We then compare the Jacobian metrics against extraction performance, restricting to kinematic points with similar beam energies. To assess extraction performance, we consider the replica variance, rather than $\delta^2_i$, since the true CFF value is in principle unknown. 

 For most of the 8 CFFs, we report general negative correlations between $\mathcal{S}_i$ and $\rm{Var} [\hat{p}_i]$ for points with similar beam energies. Results for select CFFs across the 25 points satisfying $5.0 \,\mathrm{GeV} \leq k \leq 6.0 \, \mathrm{GeV}$ are displayed in Figure~\ref{fig:experimental_correlation_5-6}. We note in particular that unlike in the pseudodata study (refer to Figure~\ref{fig:fixed_subset_delta_v_S}(b)), the extraction performance in the experimental case does not appear in obvious kinematic strands (which likely resulted from the uniformity of the KM-15 model). As such, diagnostics such as the ones considered are even more important for discerning constrainability when applied to real data.

\section{Conclusions and outlook}
\label{sec:conclusions}

In this study, we explored whether Jacobian analysis of the BKM function could better inform numerical extractions of CFFs. Specifically, we generated pseudodata on the five DVCS observables throughout a kinematic region consistent with the twist-2 approximation, computed several metrics from the Jacobian SVD for each restricted BKM function (corresponding to a subset of available observables) at each kinematic point, then assessed each metric's predictions against corresponding local 8 CFF numerical extractions. Of the metrics considered, the constraint strength $\mathcal S_i$ was the most consistent, showcasing moderate correlations with extraction error for the majority of the CFFs both when the observable subset was fixed and kinematics were allowed to vary and when the kinematics were fixed and the observable subset was varied. 

Although the constraint strength metric $\mathcal S_i$ was correlated with extraction performance, we emphasize that it was more a crude demonstration of the potential utility of Jacobian analysis than a rigorous indicator of extraction performance, and we note the likelihood of metrics with more predictive power. As was shown in Section \ref{sec:methodology}, $\mathcal S_i$ can be computed from a partial derivative completely independently from the singular value decomposition. As such, it does not account directly for behavior along singular directions (linear combinatons of pure CFF directions) along which error from numerical inversion is most predictable. While not explored in this paper, further analysis of off-diagonal terms of the Fisher matrix $A^T_SA_S$, as well as complete reparameterization of the BKM function in terms of singular directions prior to extraction, are direct approaches to incorporate information from the SVD that may result in more predictive power.

The simultaneous pseudodata fits confirm the theory predictions based on the sensitivities expected from the interference and DVCS terms in Sec.~\ref{sec:theory}. Across the sampled kinematics, adding the unpolarized cross section improved the extraction of all eight CFF components on average, with a larger improvement for the real parts. As predicted, the beam-charge asymmetry preferentially improved real parts, and the beam-spin asymmetry preferentially improved imaginary parts, especially for $\H$ and $\Ht$. Longitudinal target polarization also improved $\Im\H$ and $\Im\Ht$, with significantly more improvement to $\Im\Ht$, while beam-target double-spin asymmetry improved the real parts over the imaginary parts, with its largest improvement for $\Re\Ht$, as predicted. The constraint strength metric was able to predict these qualitative patterns that are consistent with theory, indicating which measurements are most likely to improve the extraction. 

These results motivate using metrics that incorporate different directions in CFF space to compare proposed measurements at the kinematics and precision an experiment expects to achieve. One natural test would be to start from the kinematic regimes with cross-section and beam-spin data, then identify where adding the projected beam-charge measurements at JLab~\cite{CLAS:2021gwi, Dutrieux:2021ehx} would improve the extraction of $\Re\H$ and $\Re\Ht$. We could also build on existing studies on DVCS at the future Electron-Ion Collider~\cite{Aschenauer:2013hhw, Aschenauer:2025cdq, Cao:2023wyz, Huang:2025wdq} by examining where adding the longitudinal target-spin asymmetry would most improve the extraction of $\Im\Ht$, and those in which the double-spin asymmetry would most improve the extraction of $\Re\Ht$. When investigating the impact of these future experiments, the full Fisher matrix could help determine whether the proposed measurements constrain a combination of CFFs that our existing measurements leave uncertain.

\begin{acknowledgements}
    We acknowledge assistance from ChatGPT 5.6 Sol (OpenAI) in the generation of code used throughout this study. All scripts are housed in the GitHub repository for this study \cite{ranjan_dvcs_jacobian_code_2026}. Results were validated through manual inspection of code produced as well as separate validation tests developed with assistance from artificial intelligence. The authors take full responsibility for the results of this study. We acknowledge the University of Virginia’s Research Computing group for providing access to the Rivanna high-performance computing cluster for this study.
\end{acknowledgements}

\bibliography{refs}

\end{document}